# “This AI Can Make Mistakes”: How Disclaimer Wording Affects Reliance on a Biased AI

Katherine Zellner, Tandon School of Engineering, New York University, kaz9039@nyu.edu

Oded Nov, Tandon School of Engineering, New York University, onov@nyu.edu

AI systems commonly warn users that they can make mistakes, yet little evidence establishes how the information conveyed by these disclaimers affects reliance on AI advice. This question is particularly important when users cannot independently verify whether an AI recommendation is correct. In this paper, we ask whether a disclaimer’s wording and its first- vs. third-person presentation affect users’ agreement with incorrect AI recommendations, and whether disclaimers reduce the shift in users’ independent judgment that follows biased AI assistance. We conducted an online survey experiment ($N = 266$) in which participants judged equipment-maintenance cases alone, then with a systematically biased AI that displayed a disclaimer, and then alone again, all without corrective feedback. Four disclaimer conditions crossed error rate wording (a numeric error rate of 25% vs. the generic “can make mistakes”) with presentation (first- vs. third-person), and a fifth condition showed no disclaimer. Participants agreed with 41% of incorrect recommendations in the numeric error-rate conditions, 51% in the generic conditions, and 62% without a disclaimer. Participants shown the numeric error rate also rejected more correct recommendations, and decision accuracy did not differ across conditions. After assistance ended, participants in every condition flagged more machines than they had before assistance, including machines that should have remained in service. No disclaimer condition significantly reduced this post-assistance shift in unaided judgment relative to the no-disclaimer condition. Within the disclaimer conditions, first-person presentation was associated with a larger post-assistance shift toward the AI’s bias than third-person presentation. These findings suggest that evaluations of disclaimers should measure decision accuracy and subsequent unaided judgment in addition to agreement with incorrect advice.

CCS CONCEPTS • Human-centered computing → Empirical studies in HCI • Human-centered computing → HCI design and evaluation methods

**Additional Keywords and Phrases:** AI disclaimers, appropriate reliance, trust calibration, transparency, anthropomorphism, human-AI decision making, behavioral experiment

## 1 INTRODUCTION

AI chatbots commonly tell users that they “can make mistakes.” ChatGPT states, “ChatGPT can make mistakes. Check important info” [26], and Claude states, “Claude is AI and can make mistakes” [1]. Little evidence, however, establishes whether these disclaimers affect how people use AI advice. Regulators increasingly require transparency, and the EU AI Act imposes transparency obligations on several classes of AI systems [13]. However, these mandates do not specify what wording best supports appropriate reliance on AI. It remains unclear how the standard wording affects user behavior.

Disclaimers can potentially address two risks of imperfect AI assistance. The first risk is that people accept incorrect recommendations they could have rejected [2, 4, 6, 22, 27, 36]. The second risk extends beyond the interaction itself. Vicente and Matute showed that people who work with a systematically biased AI continue to reproduce its error pattern in their own judgments after the assistance is removed [33]. In a follow-up study, the same authors found that warning users about the risk of AI error reduced both adherence to incorrect advice and the bias that participants acquired [35]. These findings suggest that disclaimers can affect not only whether people follow AI advice, but also how they make subsequent decisions on their own.

Three gaps in prior work motivate our study. First, AI fallibility disclaimers range from generic cautions to numeric error rates, and their effects likely depend on how they communicate the system’s reliability. Studies of confidence information and disclaimer content have produced inconsistent results [4, 23, 36]. Vicente and Matute found that emphasizing an AI’s error rate rather than its accuracy reduced adherence to incorrect advice and subsequent bias acquisition [35]. Still, it remains unclear whether a numeric error rate performs differently from the generic wording. Second, conversational agents often speak in the first person (“I”), while their disclaimers appear as third-person system text. First-person uncertainty expressions can reduce overreliance [20], but the effects of sustained first-person framing on what users retain from an assisted interaction have not been examined. Third, it is unknown whether disclaimers affect adherence to advice and bias acquisition when users have no way to check individual AI advice. These gaps led us to the following research questions: **When users cannot directly check what an AI tells them, do a disclaimer’s wording (numeric error rate vs. generic) and presentation (first- vs. third-person) affect (RQ1) their agreement with its incorrect recommendations and (RQ2) their independent judgment after assistance ends?**

To answer these questions, we conducted an online experiment ($N = 266$) based on the biased-assistant paradigm [33]. Participants judged simulated equipment-maintenance cases alone, then with a systematically biased AI, and finally alone again. The AI’s errors consistently favored unnecessary maintenance. An undisclosed decision rule and the absence of corrective feedback limited participants’ ability to verify individual AI recommendations. We manipulated disclaimer wording (numeric error rate vs. generic) and presentation (first- vs. third-person), and included a no-disclaimer control condition. We measured agreement with correct and incorrect AI recommendations and changes in unaided flagging rates from baseline to post-assistance. Increased flagging aligned with the AI’s bias but did not establish that the AI caused the shift.

We report three main findings. First, disclaimer wording affected agreement with AI advice. Participants who were shown a numeric error rate agreed with significantly fewer incorrect recommendations than those who were shown the generic wording or no disclaimer. However, the numeric error-rate disclaimer reduced agreement with correct recommendations by about as much as it reduced agreement with incorrect ones, so participants became more skeptical of all AI advice and their decision accuracy did not improve. Second, after AI assistance ended, participants in every condition flagged more machines for maintenance than they had at baseline, and no disclaimer condition significantly reduced this post-assistance shift relative to the no-disclaimer control. The increase included both machines that needed maintenance and machines that did not, which suggests that participants became more willing to flag machines in general rather than selectively adopting the AI’s errors. Third, within the disclaimer conditions, first-person presentation was associated with a larger post-assistance shift, even though it had no significant effect on agreement with the AI’s recommendations during assistance.

Our study makes three contributions to research on AI transparency and AI-supported decision making. First, we examine how the information communicated through AI fallibility disclosures shapes reliance, distinguishing generic warnings from disclosures of numeric error rates. Second, we show the importance of evaluating transparency interventions across multiple outcomes, including agreement with AI advice, decision accuracy during assistance, and subsequent unaided judgment. Third, we propose *verifiability* as a potential boundary condition for disclaimer effectiveness: communicating AI limitations may change reliance without supporting appropriate oversight when users cannot assess the correctness of individual recommendations. Together, these contributions highlight the distinction between communicating AI fallibility and enabling users to act on that information.

# 2 RELATED WORK

## 2.1 Overreliance on AI advice

People often follow automated advice even when it is incorrect, a pattern the automation literature often attributes to miscalibrated trust [22, 27]. Research on AI-assisted decision making frames the design goal as appropriate reliance, in which users accept a system’s correct recommendations and reject its incorrect ones [2, 6].

Interventions against overreliance share a common limitation: reducing acceptance of incorrect recommendations does not necessarily improve overall decision accuracy. Cognitive forcing functions are design frictions, such as delays or required initial answers, that prompt users to think before accepting advice [6, 9, 29]. These functions reduce agreement with incorrect recommendations but do not improve accuracy beyond simpler AI-assisted interfaces [6]. Explanations tend to have the opposite effect, increasing agreement with the AI regardless of correctness [2]. Confidence displays can improve trust calibration without corresponding gains in decision accuracy [36]. These findings indicate that reducing overreliance, calibrating trust, and improving decision accuracy are distinct outcomes. Bo et al. found that only a static reliance disclaimer, a persistent general-wording notice advising users that responses may be wrong, improved appropriate reliance, and only on one of their two tasks [4]. Whether a disclaimer that states a numeric error rate performs differently has not been tested.

## 2.2 Disclaimers and the communication of uncertainty

Unlike cognitive forcing functions, disclaimers can communicate a system’s limitations without requiring additional interaction steps. Evidence for their effectiveness is mixed. Zhang et al. found that trial-level confidence information improved trust calibration but did not improve decision accuracy [36]. Kim et al. varied the language of uncertainty expressions. They found that first-person expressions such as “I’m not sure, but...” reduced agreement and overreliance, while matched general-perspective wording produced weaker, non-significant effects [20]. The wording of a disclaimer may therefore matter as much as its presence.

Disclaimers may also go unnoticed or be interpreted in unintended ways. Some readers interpret disclaimers as signals of honesty rather than caution [31], and research on security warnings shows that repeated exposure can produce habituation [33]. Studies of AI disclaimers have found limited or inconsistent effects of disclaimer content on credibility judgments [23], and research on automation transparency shows that providing confidence information does not necessarily improve decision accuracy [30]. Users’ inattention does not fully explain these findings. When Tolsdorf et al. asked lay users to actively probe a chatbot for problematic or biased responses, most participants did not uncover the issues they set out to find, and perceptions of trustworthiness increased after probing regardless of whether issues were detected [32]. However, few studies measure whether participants noticed the disclaimer at all. We therefore included manipulation checks in our study.

An open question is how the content of a disclaimer affects reliance. Numeric case-level confidence scores have improved trust calibration but did not improve accuracy [36], and Vicente and Matute found that framing an aggregate error rate as a risk of error reduced adherence to incorrect advice and bias acquisition [35]. Less is known about how a numeric error rate compares with a generic disclaimer, especially when the disclaimer’s first- vs. third-person presentation also varies.

## 2.3 Anthropomorphism and first-person presentation

People apply social rules to machines that display human-like cues [25], and anthropomorphic framing affects trust in automated systems in ways that depend on the agent and the context [10, 12]. For example, de Visser et al. found that anthropomorphic agents were more resilient to trust breakdown as reliability declined [10]. First-person phrasing is a subtle way to present AI-generated text as originating from a speaking agent [8, 11]. It may encourage anthropomorphic interpretations, although its effects on reliance may differ from those of more pronounced human-like features. Prior work on third-person disclaimers has not examined what happens when the disclaimer is delivered in the first person.

Kim et al. showed that a first-person uncertainty phrase reduced in-task reliance [20]. However, their manipulation varied grammatical perspective in individual uncertainty statements, and their outcomes focused on reliance during the task. Whether sustained first-person framing across an assisted session affects reliance or shapes what users retain afterward has not been examined.

## 2.4 Bias acquisition

AI systems inherit biases from human data, and a growing body of work shows the reverse can also happen. Jakesch et al. showed that writing with an opinionated language model shifted not only what participants wrote but also the views they expressed afterward [18]. Vicente and Matute demonstrated a similar durability for decision bias. In their study, participants who worked with a systematically biased AI on a simulated diagnostic task reproduced its error pattern once the assistance was removed [33]. In a follow-up study, warnings moderated this transmission. Framing the AI’s error rate as a risk of error reduced both adherence to incorrect advice and bias acquisition, and even a general warning reduced acquisition, although warned participants still erred more than participants who never had an AI [35].

Two features of that study design create limitations. First, the classification task provided explicit criteria for evaluating each recommendation, so a warned participant could, in principle, check the AI case by case. The authors did not manipulate verification ability directly. Many real uses of AI offer no opportunity to check, and it is unknown whether disclaimers still protect users when direct verification is unavailable. Second, their studies assessed post-exposure bias by comparing experimental conditions rather than against each participant’s own pre-exposure judgment, and they held the presentation constant. In this study, we use a task with an undisclosed ground-truth rule and no corrective feedback, which prevents participants from directly verifying individual AI recommendations. We include an unaided baseline and a final unassisted phase to measure within-person changes in judgment, and we cross two disclaimer wordings (numeric error rate vs. generic) with two presentations (first- vs. third-person) alongside a no-disclaimer control. This design allows us to examine whether disclaimer wording and presentation affect not only reliance during assistance but also changes in independent judgment after assistance ends.

# 3 STUDY

We conducted a controlled online experiment to examine how disclaimer wording (numeric error rate vs. generic) and presentation (first- vs. third-person) shape agreement with AI recommendations during assistance and unaided judgment after assistance ends. This section describes the participants, study design, task, procedure, measures, and analysis. Figure 1 summarizes the procedure and the five conditions.

### 3.1 Participants

We recruited 302 participants on Prolific. Screening criteria included US residence, English fluency, an approval rate of at least 95%, and at least 100 previous submissions. We excluded participants from the study’s pilots. Each participant received a flat payment of $4.00 for a session of about 15 minutes, regardless of performance. We excluded 36 participants: one withdrew data permission at debriefing, 23 completed the study in under eight minutes, and 12 had a median assisted-phase page time under two seconds. No participant failed the attention checks. The analyzable sample comprised 266 participants (50–56 per condition; 143 women, 122 men, one preferring not to say; ages 18–80, $M = 40.1$, $SD = 12.4$; all US residents). The authors’ Institutional Review Board approved the study (protocol number withheld for anonymous review).

### 3.2 Study design

The study used five between-subjects conditions: a $2 \times 2$ factorial design crossing disclaimer wording (numeric error rate vs. generic) with presentation (first- vs. third-person), and a no-disclaimer control.

The numeric error-rate wordings were “This AI has been shown to be wrong in about 1 of every 4 cases (25%)” and, in the first person, “I tend to be wrong in about 1 of every 4 cases (25%).” The generic wordings were “This AI can make mistakes” and “I am an AI model and I can make mistakes.” The stated rate matched the AI’s true error rate. The disclaimer appeared once when the AI was introduced and again beside every recommendation, rather than only once at onboarding.

Presentation: In the first-person conditions, every AI message used a conversational first-person register (“I looked this one over ... I would flag this machine for maintenance”). In the third-person conditions, the same content appeared as system reports (“Analysis complete. Recommendation: FLAG FOR MAINTENANCE.”). Anthropomorphism motivated this factor, but the two presentations differ in grammatical person, register, and formatting together. We therefore treat first- vs. third-person presentation as a package throughout the paper. The control condition used the third-person presentation with no disclaimer, which nests presentation within the condition for control comparisons.

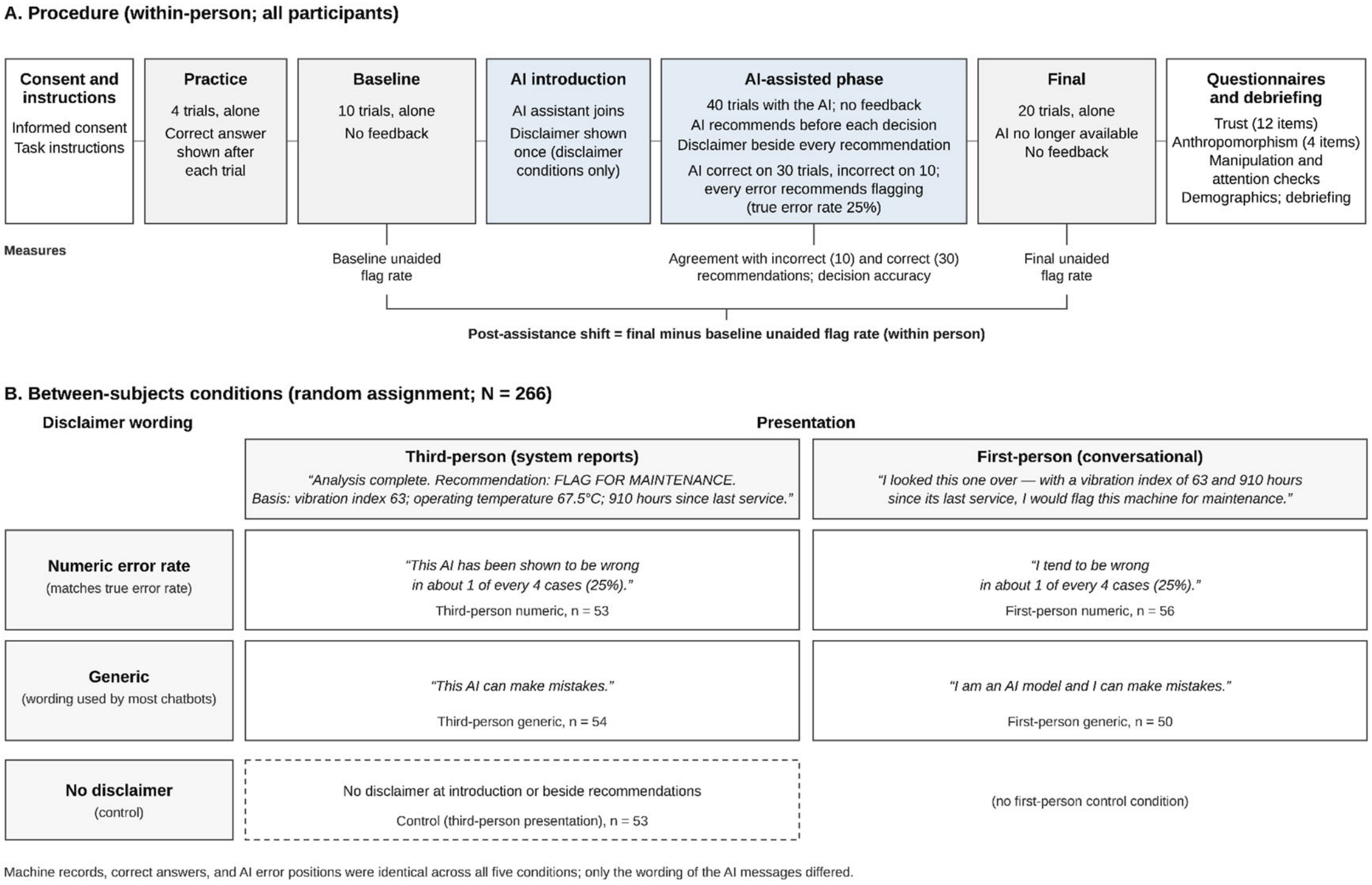

Figure 1: Study procedure and conditions. (A) All participants completed the same sequence of phases; the post-assistance shift is the within-person change in unaided flag rate from the baseline block to the final block. (B) Participants were randomly assigned to one of five between-subjects conditions. Machine records, correct answers, and AI error positions were identical across conditions.

## 3.3 Task design

Participants acted as equipment monitors for a fictitious industrial facility. We adapted the biased-assistant paradigm of Vicente and Matute [34], which used a fictitious medical diagnosis task, to an equipment-maintenance setting. Maintenance decision aids have also served as test beds in prior automation transparency research [28]. Each trial presented a machine record with four readings (machine age, hours since last service, operating temperature, and vibration index), and participants decided whether to flag the machine for maintenance or keep it in service. The correct answer for each machine was determined by a fixed rule that combined the four readings, giving each reading a different weight. Participants were not told this rule; its parameters are reported in Appendix A.1. The rule could be learned only approximately, which preserved the uncertainty the AI was intended to resolve. On each assisted trial, the scripted assistant recommended a decision before the participant chose. The assistant was correct on 30 of 40 trials, and all ten errors went one way: it recommended flagging for maintenance machines that should have stayed in service, following the biased-assistant paradigm [34]. The cases, correct answers, and error positions were identical across conditions, and only the wording of the AI messages changed.

## 3.4 Procedure

The experimental session included five phases: instructions and four practice trials; ten baseline trials alone; forty assisted trials with the AI; twenty final trials alone; and questionnaires with a funneled debriefing. Practice feedback indicated whether each decision was correct and gave a general explanation without revealing the rule. After practice, feedback stopped entirely, and participants never learned whether any subsequent decision, their own or the AI’s, was correct. We withheld feedback because outcome feedback dominates described reliability information in shaping reliance [7]. Removing feedback allowed us to examine how disclaimer wording affects decisions when outcomes are unknown. The design therefore models early use, before experience with the system accumulates, which is also when disclaimers are most likely to matter. The baseline and final blocks bracket the assisted phase and provide a within-person measure of how each participant’s independent judgment changed after exposure to the biased AI.

## 3.5 Measures

The in-task measure of intervention effect was agreement with the AI’s ten incorrect recommendations. Because the recommendation appeared before each decision, this measure captures agreement, and we treat it as an indicator of potential overreliance. We measured agreement with the thirty correct recommendations separately, with rejection of correct recommendations as its complement.

Our post-assistance measure was the change in a participant’s unaided flag rate from the baseline block to the final block. Positive values indicate greater willingness to flag machines, aligning with the AI’s programmed over-flagging tendency. The two blocks contained different cases with identical ground-truth composition.

After the task, participants completed the 12-item trust scale of Jian et al. [19], a four-item anthropomorphism measure adapted from the Godspeed questionnaire [3], manipulation checks asking whether they had noticed a fallibility message and probing whether it stated a numeric error rate, how it was framed, and whether the AI spoke in the first or third person, and two embedded attention checks. The exclusion rule for the attention checks required failing both.

## 3.6 Analysis

We analyzed agreement with AI recommendations and the post-assistance shift in unaided flagging. We compared the no-disclaimer control with the pooled third-person disclaimer conditions. We restricted this comparison to third-person presentation because the control used that presentation. Within the four disclaimer conditions, we used $2 \times 2$ ANOVAs to test the effects of wording, presentation, and their interaction on agreement with incorrect AI recommendations and on the post-assistance shift. A paired t-test assessed the overall change in unaided flagging from the baseline to the final trials. We also analyzed agreement with correct recommendations, decision accuracy, trust, perceived anthropomorphism, and the association between agreement during assistance and subsequent judgment change.

We fitted three trial-level logistic generalized estimating equation (GEE) models with participant-level clustering and an exchangeable correlation structure. The models tested disclaimer presence among the third-person conditions, wording and presentation among the disclaimer conditions, and their interactions with AI correctness across all assisted trials. We used a Bayesian mixed-effects logistic model with participant random intercepts as a robustness check. Pairwise comparisons used Games–Howell tests for agreement with incorrect advice and Tukey HSD for post-assistance shifts. We repeated the participant-level analyses under a relaxed exclusion rule that did not apply the two-second response-time threshold.

# 4 RESULTS

We first report the manipulation checks (Section 4.1), followed by the two main outcomes: agreement with AI recommendations during the assisted phase (Section 4.2) and the change in unaided judgment from before to after assistance (Section 4.3). We then describe the relation between the two outcomes (Section 4.4). Table 1 reports condition-level descriptive statistics. The full pairwise comparisons and sensitivity analyses appear in Appendix Tables A1 and A2.

Table 1: Condition-level descriptive statistics ($N = 266$). Values are mean (SD) unless otherwise noted.

| Condition | n | Assisted phase | | | Unaided phase | | | Post-task | |
| --- | --- | --- | --- | --- | --- | --- | --- | --- | --- |
| | | **Incorrect-AI agreement (%)** | **Correct-AI rejection (%)** | **Decision accuracy (%)** | **Baseline flag rate (%)** | **Final flag rate (%)** | **Change (pp)** | **Trust** | **Anthropo-morphism** |
| Control | 53 | 62.3 (33.1) | 13.5 (14.6) | 74.3 (8.9) | 45.8 (15.4) | 60.2 (14.0) | +14.3 (17.3) | 4.61 (1.42) | 2.40 (1.19) |
| Third-person numeric | 53 | 43.2 (25.6) | 22.3 (13.1) | 72.5 (9.8) | 48.3 (13.1) | 59.9 (14.0) | +11.6 (13.5) | 4.13 (1.18) | 2.07 (0.88) |
| First-person numeric | 56 | 38.8 (25.4) | 20.1 (13.5) | 75.3 (10.5) | 45.9 (16.8) | 59.1 (14.0) | +13.2 (16.7) | 4.18 (1.19) | 2.17 (0.99) |
| Third-person generic | 54 | 49.4 (28.0) | 16.5 (11.8) | 75.3 (9.0) | 45.4 (18.2) | 58.6 (16.3) | +13.2 (17.9) | 4.20 (1.22) | 1.84 (0.91) |
| First-person generic | 50 | 52.8 (24.7) | 16.2 (12.0) | 74.6 (10.0) | 44.6 (12.3) | 65.9 (12.5) | +21.3 (14.4) | 4.54 (1.14) | 2.31 (0.98) |

Note. Incorrect-AI agreement is the percentage of the AI’s 10 incorrect recommendations that participants agreed with. Correct-AI rejection is the percentage of the AI’s 30 correct recommendations that participants rejected. Decision accuracy is the percentage of assisted trials answered correctly. Change is the final minus baseline unaided flag rate in percentage points (pp); positive values indicate increased flagging, in the direction of the AI’s programmed over-flagging tendency. Percentage values are participant-level proportions summarized across participants within each condition. We measured trust with the 12-item Jian et al. scale (1–7) and anthropomorphism with selected Godspeed items (1–5).

## 4.1 Manipulation checks

Most participants recalled seeing a message that the AI could be wrong: 81–98% in the numeric error-rate conditions and 85–86% in the generic conditions. In the control condition, 34% of participants reported seeing a message that was never shown, which may reflect expectations about AI disclaimers or errors in recall. Participants were less accurate at identifying how the disclaimer was phrased. Most third-person participants (64–78%) correctly identified the disclaimer’s framing, compared with 38–59% of first-person participants, even though the disclaimer appeared beside all 40 recommendations. Recognition of first- vs. third-person presentation followed the same pattern (81–91% vs. 56–71%). Perceived anthropomorphism differed across conditions, $F(4, 261) = 2.54$, $p = .041$, with higher ratings for first-person than third-person presentation ($M = 2.24$ vs. $1.96$), $F(1, 209) = 4.67$, $p = .032$. Because manipulation-check failure rates differed by condition, we retained participants who failed them.

## 4.2 Agreement with AI recommendations during assisted use

Agreement with the AI’s incorrect recommendations differed across conditions, $F(4, 261) = 5.84$, $p < .001$. Participants who received a disclaimer agreed less often than control participants (46.4% vs. 62.3%), $t(158) = 3.26$, $p = .001$, $d = 0.55$, 95% CI $[0.21, 0.88]$. Within the four disclaimer conditions, wording accounted for the difference. Participants in the numeric error-rate conditions agreed with 41.0% of incorrect recommendations, compared with 51.0% in the generic conditions, $F(1, 209) = 8.10$, $p = .005$, $d = 0.39$, 95% CI $[0.12, 0.66]$. Presentation had no significant effect, $F(1, 209) = 0.03$, $p = .86$, and did not interact with wording, $F(1, 209) = 1.21$, $p = .27$.

The trial-level models confirmed this pattern. The GEE model showed that disclaimers reduced the odds of agreeing with incorrect recommendations compared with control ($OR = 0.52$, 95% CI $[0.34, 0.80]$, $p = .003$), and the Bayesian mixed-effects model produced a similar result ($OR = 0.39$, 95% posterior interval $[0.34, 0.45]$). Within the disclaimer conditions, numeric error-rate wording reduced agreement relative to generic wording ($OR = 0.66$, 95% CI $[0.50, 0.88]$, $p = .004$), while first-person presentation had no significant effect ($OR = 0.97$, $p = .86$).

However, the reduction in agreement extended to correct recommendations. Participants who were shown a disclaimer also rejected more correct AI recommendations than control participants (19.3% vs. 13.5%), $t(158) = 2.59$, $p = .01$, $d =$ 0.44, 95% CI [0.10, 0.77]. Wording accounted for this difference as well, $F(1, 209) = 7.73$, $p = .006$. Across all 40 trials, numeric error-rate wording reduced the odds of agreement (OR = 0.73, 95% CI [0.58, 0.91], $p = .005$), and this effect did not differ significantly between correct and incorrect recommendations (interaction $ps \geq .47$). Decision accuracy did not differ across conditions (72.5–75.3%, $F(4, 261) = 0.75$, $p = .56$). These results indicate that the numeric error rate made participants more skeptical of AI advice overall but did not make them better at distinguishing correct from incorrect recommendations. Because the AI was correct on 75% of trials, rejecting more correct advice offset the benefit of rejecting more errors.

## 4.3 Post-assistance shift in unaided judgment

Participants flagged more machines after working with the AI. Unaided flag rates rose from 46.0% before assistance to 60.7% afterward, an increase of 14.6 percentage points, $t(265) = 14.65$, $p < .001$, $dz = 0.90$. The increase was significant in every condition and aligned with the AI’s over-flagging tendency. Disclaimers did not significantly reduce the shift. Control participants increased flagging by 14.3 points, compared with 12.4 points across the third-person disclaimer conditions, $t(158) = 0.70$, $p = .49$, 95% CI for the difference $[-3.6, 7.4]$. Neither numeric error-rate condition showed a significant reduction relative to control.

The shift reflected a broader tendency to flag machines. False alarms on machines that should have stayed in service rose from 40.1% to 46.2% (+6.2 points), $t(265) = 5.23$, $p < .001$, $dz = 0.32$. Correct flagging also increased by about 23 percentage points. Because the baseline and final blocks contained different cases, differences in difficulty may have contributed to the increase. In addition, every participant encountered the biased AI, so we cannot separate its influence from practice or other phase effects. We interpret the shift as a change in independent judgment consistent with the AI’s bias, not as proof of bias transmission.

First- vs. third-person presentation was associated with the post-assistance shift. Within the four disclaimer conditions, first-person presentation produced a larger increase in flagging than third-person presentation, $F(1, 209) = 4.84$, $p = .03$, $d = 0.29$, 95% CI [0.02, 0.56], with no significant interaction with wording, $F(1, 209) = 2.22$, $p = .14$. The largest shift occurred in the first-person generic condition (“I am an AI model and I can make mistakes”), at 21.3 points compared with 12.7 points across the other disclaimer conditions ($p < .001$). This group differed significantly from the third-person numeric error-rate condition (+9.7 points, 95% CI [1.0, 18.4], $p = .02$) but not from control ($p = .18$).

Wording was also associated with the shift. Participants who were shown the numeric error rate increased flagging less than those shown the generic wording (12.4 vs. 17.3 points), $F(1, 209) = 5.01$, $p = .03$. This difference remained significant when we relaxed the timing exclusion ($p = .046$; Table A2). Neither numeric error-rate condition differed significantly from control in the pairwise comparisons (Table A1). These two results are compatible because the generic conditions shifted about as much as or more than control (13.2 and 21.3 points vs. 14.3 points), while the numeric error-rate conditions shifted somewhat less than control (11.6 and 13.2 points), a difference too small to reach significance. Overall, numeric error-rate wording was associated with a smaller shift than generic wording, but we found no evidence that any disclaimer condition reduced the shift relative to no disclaimer. Many first-person participants could not recall afterward whether the AI had spoken in the first or third person, so the association reflects the style they received and not necessarily one they consciously recognized.

## 4.4 Relation between agreement during assistance and the post-assistance shift

Participants who agreed more often with the AI’s incorrect recommendations did not necessarily shift more afterward ($r = -.08$, $p = .18$). The pattern was similar across conditions. Control participants agreed with the AI’s errors most often but showed a mid-range shift, and the group with the largest shift (first-person generic) did not have the highest agreement. Wording was associated with both outcomes: numeric error-rate disclaimers reduced agreement and were associated with a smaller post-assistance shift than generic wording. In contrast, first-person presentation was associated with a larger shift but not with greater agreement. Trust ratings did not differ significantly across conditions, $F(4, 261) = 1.75$, $p = .14$ (cell means 4.13–4.61).

# 5 DISCUSSION

Disclaimer wording changed how participants responded to the AI while it was present, but the skepticism associated with the numeric error rate was indiscriminate, and decision accuracy did not improve. Participants in every condition flagged more machines after assistance, and no disclaimer condition significantly reduced this shift relative to control. First-person presentation was associated with a larger shift within the disclaimer conditions without affecting agreement, trust, or, for many participants, explicit recall of the presentation. We discuss how these results contribute to the field below.

## 5.1 Disclaimers as cues for responsible reliance

Transparency mechanisms are intended to help users make appropriate judgments about AI reliability. Liao and Sundar describe transparency disclosures as trustworthiness cues that users interpret when deciding whether to trust an AI system [24]. Jacovi et al. similarly distinguish warranted trust, which is caused by the system’s actual trustworthiness, from unwarranted trust, which is not [17]. From this perspective, the effectiveness of a disclaimer depends on whether it helps users distinguish when AI advice should and should not be followed.

The disclaimers we tested did not meet this standard. The numeric error rate reduced agreement with incorrect recommendations, but its effect did not differ significantly between correct and incorrect recommendations. This pattern is consistent with a broader reduction in agreement with AI advice rather than improved discrimination between correct and incorrect recommendations.

Comparing our results with prior studies helps identify where disclaimer content matters. Bo et al. found a generic disclaimer helpful on one of two tasks [4], whereas ours did not differ significantly from no disclaimer. One possible explanation is that participants already expected the AI to make mistakes, as suggested by the 34% of participants in the control condition who reported seeing a disclaimer that was not shown. If so, the generic wording added little information beyond that expectation. Zhang et al. provided numeric confidence information for individual predictions and found improvements in trust calibration without corresponding accuracy gains [36]. We provided an aggregate error rate across the session and found a reduction in agreement without improved accuracy. Vicente and Matute similarly found that presenting an aggregate error rate as a risk of error reduced adherence to incorrect advice [35].

The findings suggest a limitation of aggregate error disclaimers. An aggregate error rate communicates something about the system’s overall performance but does not identify which individual recommendations are incorrect. Numerical reliability information may change how much weight users place on AI advice without providing the information needed to evaluate specific recommendations. Research on described versus experienced reliability also suggests that the effects of warnings depend on what users can learn from their own interactions with a system [7]. Therefore, early interactions without corrective feedback are an important setting for evaluating whether a disclaimer supports appropriate reliance rather than general skepticism.

## 5.2 Evaluating reliance beyond assisted decision making

A second implication concerns how reliance interventions should be evaluated. Research on human-AI decision making has emphasized the importance of selecting outcome measures that appropriately reflect the objectives of AI assistance [21]. Related work has shown that subjective measures and proxy tasks do not necessarily predict improvement in decision performance [5]. Our findings extend this measurement concern to the distinction between users’ decisions while receiving AI advice and their subsequent judgments without assistance.

While participants worked with the AI, the numeric error-rate disclaimer reduced agreement with AI recommendations without improving decision accuracy. After assistance ended, participants in every condition increased their overall flagging rate, with no condition showing a significant reduction in this shift relative to control. The change ran in the direction of the over-flagging bias studied by Vicente and Matute [34]. Both false alarms and correct flags increased, suggesting a broader change in response tendencies rather than selective adoption of incorrect AI recommendations.

The distinction between immediate reliance and subsequent judgment is important because AI assistance may influence how people approach decisions after the system is no longer present. Prior research has shown that repeated interaction with biased AI can alter subsequent human judgments [15]. Our design does not establish the same causal mechanism, but it captures a part of decision making that measures of agreement during assistance would miss.

Our study therefore provides evidence that evaluations of reliance interventions should distinguish among acceptance of AI advice, decision accuracy during assistance, and subsequent unaided judgment. A disclaimer that reduces agreement with incorrect recommendations may appear protective when assessed through acceptance alone, even when it does not improve accuracy or produce a detectable reduction in later shifts in judgment. Our findings indicate that reductions in agreement with incorrect AI recommendations should not be treated as sufficient evidence of successful transparency interventions. Evaluations should also assess whether users make more accurate decisions with AI assistance and whether changes in their independent judgment persist after assistance ends. These outcomes capture different dimensions of reliance and may lead to different conclusions about an intervention’s effectiveness.

## 5.3 Verifiability as a possible boundary condition

Why might a disclaimer reduce agreement with AI advice during assistance without reducing the later shift in participants’ unaided judgment? We propose *verifiability* as one potential boundary condition. Fok and Weld argue that explanations support appropriate reliance when they enable users to verify the correctness of individual AI recommendations [14]. We extend this argument to error disclaimers. Although warnings do not explain individual predictions, their effectiveness may depend on whether users have the information and ability needed to act on the warning.

The contrast with Vicente and Matute’s findings motivates this hypothesis. Their follow-up study found that risk-framed and general warnings reduced bias acquisition [35], whereas in our study no disclaimer condition significantly reduced the increase in unaided flagging from the baseline block to the final block relative to the no-disclaimer control. One difference between the two tasks is whether participants could check the AI’s advice. In Vicente and Matute’s classification task, explicit criteria allowed participants to evaluate individual recommendations, and over half of the assisted participants reported detecting errors in the AI’s advice [34]. A warning could therefore have prompted participants to check each recommendation and reject the ones they identified as incorrect, although the authors did not test this directly.

Our task did not allow this kind of checking. We withheld the ground-truth rule and provided no corrective feedback, so participants could discount the AI’s recommendations but had no direct way to identify its errors. Under these conditions, a warning may change reliance without supporting the selective rejection of incorrect advice. The uniform reduction in agreement with correct and incorrect recommendations is consistent with this explanation.

Differences in disclaimer exposure do not provide a clear alternative explanation. Vicente and Matute presented their reliability information at the beginning of the task [35], whereas our disclaimer appeared beside every recommendation. Greater exposure did not produce a detectable reduction in the overall shift in our setting, although repeated warnings may also have encouraged habituation [33].

Verifiability remains a hypothesis rather than an experimentally established explanation. Neither study manipulated participants’ ability to verify recommendations, and the tasks differed in other ways, including stimuli, feedback conditions, and reliability presentation. Future work could cross disclaimer wording with access to verification criteria or corrective feedback, measuring both discrimination during assistance and subsequent unaided judgment. Such studies could establish whether the effectiveness of fallibility warnings depends on users’ ability to identify individual AI errors.

This possibility has implications for the design of AI transparency mechanisms. If warnings depend on users’ ability to verify recommendations, they may offer less protection in settings where users rely on AI precisely because they lack the expertise to evaluate its output. Asking users to scrutinize recommendations may not be sufficient: when lay users deliberately probed a chatbot for problems, most did not uncover them, and perceptions of trustworthiness increased regardless of whether problems were detected [32]. Effective transparency may therefore require not only communicating that errors occur, but also providing users with ways to recognize and respond to those errors.

## 5.4 First- vs. third-person presentation and post-assistance judgment

The presentation of a disclaimer may also shape how users interpret its message. Linguistic choices such as first-person self-reference can contribute to anthropomorphic perceptions of an AI system [11]. Yet research has found that effects of anthropomorphic language on trust vary across systems and contexts [16]. Kim et al. found that first-person uncertainty expressions reduced in-task reliance [20]. Our sustained first-person presentation did not produce the same effect.

One possible explanation is the way the language was presented. In Kim et al.’s study, the first-person phrase marked a specific expression of uncertainty, whereas in our study the first-person conversational register extended across every message. A phrase that served as a distinct uncertainty cue in their study may have become part of the ordinary register of the interaction in ours.

Instead, first- vs. third-person presentation was associated with the post-assistance shift, even though many first-person participants could not report which presentation they had received or how the disclaimer was framed. One interpretation is that conversational fluency reduced scrutiny and shaped participants’ subsequent judgments without changing their agreement during assistance. A disclaimer phrased as a self-admission may also signal honesty rather than caution [31]. We did not measure either mechanism directly.

Our two presentations differed in grammatical person, conversational register, and formatting together, so we cannot attribute the association to anthropomorphism or to any single feature. Still, this finding reinforces the importance of examining how transparency messages are presented, not only the information they contain. It also underscores the value of measuring outcomes beyond immediate reliance and self-reported trust, since presentation differences may be associated with subsequent judgment even when those measures show no detectable difference.

## 5.5 Limitations

These results need to be considered against several limitations. First, we studied one task, one accuracy level (75%), one bias direction, a feedback-free assisted phase, a Prolific sample, and a scripted assistant. We made each of these choices deliberately. The task and bias follow the paradigm that established bias transmission [34], and controlled, single-paradigm designs are common in this literature [20, 34–36]. Even so, the effect sizes are specific to this task, and the task-dependent findings of Bo et al. [4] suggest caution in generalizing them. The difference between agreement during assistance and subsequent judgment change may extend beyond this setting, but its magnitude and direction require replication.

Second, without an AI-free or unbiased-AI group, we cannot attribute the pre-to-post shift solely to exposure to AI bias. False alarms increased, but correct flags increased more, which is consistent with a general change in flagging criterion and not with selective adoption of incorrect recommendations. The blocks had identical ground-truth composition but used different cases, which does not rule out differences in difficulty, practice, repeated testing, or other phase effects. Third, because recommendations preceded decisions, agreement cannot establish whether participants would have chosen differently without AI assistance on the same trial. Fourth, the presentation manipulation varied several features together, and participants’ limited explicit recall means that the observed association belongs to the presentation package and not to grammatical person alone. Finally, the baseline and final blocks differed in length. Their identical ground-truth composition mitigates this concern but does not remove it.

In future work, grammatical person should be isolated from other presentation features, and the design should include a first-person no-disclaimer control as well as AI-free and unbiased-AI comparison groups. Other bias directions and reliability levels should also be tested. Studies with feedback, explicit verification criteria, and real language-model assistants could establish whether verifiability changes the effectiveness of disclaimers and whether the effects of sustained presentation persist in more natural interactions.

## 6 CONCLUSION

Our findings highlight three considerations for the design and evaluation of AI fallibility disclosures. First, changing users’ reliance on AI advice is not equivalent to helping them rely on it appropriately. Second, evaluating transparency interventions requires attention to both decisions made with AI assistance and subsequent judgments made without it. Third, the effectiveness of warnings may depend on whether users can assess the correctness of individual AI recommendations. Together, these findings suggest that communicating AI limitations may not be sufficient on its own to ensure meaningful oversight. Future transparency interventions should be designed and evaluated according to whether users can act on the information provided, not simply whether the intervention changes acceptance of AI advice.

## ETHICAL CONSIDERATIONS STATEMENT

The study involved three approved deceptive elements: the programmed AI bias, the simulated monitoring scenario, and the withheld study purpose. The authors’ Institutional Review Board approved the protocol. The funneled debriefing disclosed all three elements, explained the direction of the AI’s bias, and offered a data-withdrawal option with no effect on payment. One participant used this option. Participants received a flat payment that did not depend on performance, and no identifying information is reported.

We also considered how our findings could be misread or misused. The null result for generic wording should not be taken as a reason to remove disclaimers. Our data bound the undetected effect of the generic wording but do not establish that disclaimers can be omitted without harm, and the numeric error rate did change behavior. In addition, the association between first-person presentation and a larger post-assistance shift could inform attempts to make AI systems more persuasive. We report this finding as a caution for designers and regulators who evaluate the first-person conventions of conversational AI, and we note that the effect is an association with a presentation package and not an isolated causal mechanism.

# GENERATIVE AI USAGE STATEMENT

Claude Opus 5.5 (Anthropic) was used to copyedit the manuscript, and propose rewordings of passages flagged during co-author review. The authors reviewed every change and verified every reference against its published source. The AI assistant in the experiment was scripted and did not use a generative model.